\documentclass[aps,prd,reprint,superscriptaddress,amsmath,amssymb]{revtex4-2}
\usepackage[T1]{fontenc}
\usepackage[utf8]{inputenc}
\usepackage{hyperref}
\hypersetup{hidelinks}

\begin{document}
\title{A photon-sphere bound on the Lyapunov exponents of circular orbits in Reissner–Nordström spacetime}

\author{Chuanhong Gao}
\email{chuanhonggao@hotmail.com}
\affiliation{Sichuan Technology and Business University, Chengdu 611745, China}

\author{Deyou Chen}
\email{deyouchen@hotmail.com}
\affiliation{School of Science, Xihua University, Chengdu 610039, China}
\affiliation{Key Laboratory of High Performance Scientific Computation, Xihua University, Chengdu 610039, China}

\begin{abstract}
The surface gravity $\kappa$ of a black hole does not provide a universal upper bound on the radial Lyapunov exponent $\lambda$ of unstable circular orbits. We prove analytically that, throughout the Reissner–Nordström black hole parameter range, including extremality, neutral and charged massive particles on unstable circular orbits outside the photon sphere satisfy $0<\lambda^2<\lambda_{\rm ph}^2$, where $\lambda_{\rm ph}$ is the Lyapunov exponent of the unstable photon sphere. The proof relies on a decomposition of $\lambda^2$ into a purely geometric term that decreases strictly outside the photon sphere and a strictly negative correction at finite angular momentum. The bound is sharp, as it is approached by neutral particles in the ultrarelativistic limit. Consequently, unstable timelike circular orbits violating $\lambda\leq\kappa$ exist outside the photon sphere if and only if $\lambda_{\rm ph}>\kappa$. We further extend the entropy bounds for unstable circular null geodesics to massive particles, obtaining $\lambda^2<4\pi/(27S)$, where $S$ is the Bekenstein–Hawking entropy. In the Schwarzschild limit, $\lambda$ decreases strictly with increasing orbital radius along the entire unstable circular-orbit branch, and $\lambda^2$ asymptotically approaches the entropy bound in the ultrarelativistic limit.
\end{abstract}
\maketitle

\section{Introduction}
Maldacena, Shenker, and Stanford (MSS)~\cite{MSS2016} proposed a temperature-dependent bound on chaos in thermal quantum systems with a large number of degrees of freedom.
According to this conjecture, the Lyapunov exponent characterizing the growth of chaos in such systems satisfies $\lambda_{\rm L}\leq 2\pi k_{\rm B}T/\hbar$, where $T$ is the temperature of the system. In black hole thermodynamics, the Hawking temperature is related to the surface gravity $\kappa$ of the event horizon through $T_{\rm H}=\hbar\kappa/(2\pi k_{\rm B})$~\cite{Bardeen1973,Hawking1975}. Motivated by this relation, an analogous inequality, $\lambda\leq\kappa$, has attracted considerable attention in classical particle dynamics.
In this context, the radial Lyapunov exponent $\lambda$ measures the exponential growth rate of infinitesimal radial perturbations of a classical test particle with respect to coordinate time~\cite{Cornish2003,Cardoso2009,Pradhan2016}. Hashimoto and Tanahashi~\cite{Hashimoto2017} found that the Lyapunov exponent of a particle at an unstable equilibrium maintained by an external force approaches the surface gravity in the near-horizon region of a nonextremal black hole. Subsequently, Zhao, Li, and Lü~\cite{Zhao2018} investigated the static equilibria of charged particles around charged black holes and demonstrated that the inequality $\lambda\leq\kappa$ can be violated in certain black hole spacetimes. Extending the analysis to charged particles with nonzero angular momentum, Lei and Ge~\cite{Lei2022} showed that the Lyapunov exponent of a particle on a circular orbit can exceed the surface gravity even in Reissner–Nordström (RN) spacetime. Kan, Gwak, and their collaborators~\cite{Kan2022,Gwak2022,Park2024} further examined the effects of black hole rotation and the cosmological constant on the validity of this inequality. The effects of particle angular momentum~\cite{Gao2022,Lei2024} and spin~\cite{Yang2026,Chen2026} on orbital instability have also been extensively investigated. Other related studies can be found in~\cite{LeiGeRan2021,LeiGe2023,Jeong2023,TargemaPRD2026}. These results indicate that the surface gravity does not provide a universal upper bound on the radial instability of classical particle orbits.

As a black hole approaches extremality, the surface gravity of the event horizon tends to zero~\cite{Dalui2026}, whereas the radial Lyapunov exponents of unstable circular orbits outside the event horizon can remain finite and positive~\cite{Pradhan2016,Lei2022}. Recently, Targema et al.~\cite{Targema2026} showed that, in an extremal RN black hole, the unstable photon sphere at $r_{\rm ph}=2M$ retains a finite, nonzero Lyapunov exponent despite the vanishing surface gravity. This implies that the unstable photon sphere retains a characteristic timescale for radial orbital instability even in the extremal limit. Furthermore, in RN spacetime, the unstable photon sphere and the innermost stable circular orbit (ISCO) mark the inner and outer boundaries of the unstable circular-orbit branch for neutral massive particles, respectively~\cite{Pugliese2011Neutral}. As the orbital radius approaches the photon-sphere radius, the magnitude of the specific angular momentum diverges, and the radial Lyapunov exponent approaches that of the photon sphere, whereas the exponent vanishes as the orbit approaches the ISCO. Previous studies have also revealed a close connection between the Lyapunov exponents of timelike and null circular orbits in the large-angular-momentum limit~\cite{Lei2022}. However, these limiting relations alone do not establish whether the radial Lyapunov exponent at finite specific angular momentum remains below that of the unstable photon sphere. For charged particles, electromagnetic interactions further modify the equilibrium conditions and stability properties of circular orbits~\cite{Pugliese2011Charged,Pugliese2017}. It therefore remains to be determined whether the Lyapunov exponent of the unstable photon sphere provides a common upper bound on the radial instability of neutral and charged massive particles on circular orbits outside the photon sphere.

The relation between the Lyapunov exponents of unstable circular null geodesics and the geometric and thermodynamic properties of black holes has also attracted considerable attention in recent years~\cite{Bianchi2020,Giataganas2024,Gallo2025}. In their investigation of the Penrose limit of black hole photon rings and their dynamical properties, Giataganas et al.~\cite{Giataganas2024} proposed an entropy-dependent upper bound on the Lyapunov exponent,
\begin{equation}
\lambda_{\rm ph}^{2}\leq\frac{\pi}{4S},
\label{eq:photon-entropy-bound}
\end{equation}
where $S$ denotes the Bekenstein–Hawking entropy of the black hole~\cite{Hawking1975,Bekenstein1973}. This bound was verified for the black hole spacetimes considered in their study and remains valid in the extremal limit. Subsequently, Gallo and Mädler~\cite{Gallo2025} investigated the Lyapunov exponents of unstable circular null geodesics in static, spherically symmetric black hole spacetimes within Einstein gravity and established several inequalities relating the Lyapunov exponent to the generalized surface gravity, the black hole shadow, and the horizon entropy. Under appropriate conditions on the energy-momentum tensor and the radial pressure~\cite{Gallo2025,Hod2020}, they obtained a sharper entropy bound,
\begin{equation}
\lambda_{\rm ph}^{2}\leq\frac{4\pi}{27S},
\label{eq:sharper-photon-entropy-bound}
\end{equation}
which is saturated by a Schwarzschild black hole. These studies primarily concern unstable circular null geodesics. Establishing the relation between the Lyapunov exponent of the unstable photon sphere and the radial Lyapunov exponents of massive particles would therefore help clarify the applicability of these geometric and thermodynamic constraints to massive particle orbits.

This work investigates the geometric constraints imposed by the unstable photon sphere on the orbital instability of massive particles in asymptotically flat RN spacetime. To investigate whether the limiting relation extends to finite specific angular momentum, the angular momentum dependence of the Lyapunov exponent and the radial dependence of its purely geometric contribution are examined separately. The circular-orbit conditions are then employed to establish the relation between the Lyapunov exponents of neutral and charged massive particles and that of the unstable photon sphere. It is analytically shown that, throughout the RN black hole parameter range, including extremality, neutral and charged massive particles on unstable circular orbits outside the unstable photon sphere satisfy
\begin{equation}
    0<\lambda^{2}<\lambda_{\rm ph}^{2}.
    \label{eq:photon_bound}
\end{equation}
This relation demonstrates that, despite the effects of electromagnetic interactions on the equilibrium conditions and stability of charged-particle circular orbits, the unstable photon sphere provides a common geometric upper bound on the orbital instability of neutral and charged massive particles. Furthermore, the conditions for the existence of unstable circular orbits violating $\lambda\leq\kappa$ are examined by comparing the photon-sphere exponent with the surface gravity of the event horizon. The entropy bounds in Eqs.~\eqref{eq:photon-entropy-bound} and \eqref{eq:sharper-photon-entropy-bound} are subsequently extended to massive particles. Finally, the radial dependence of the Lyapunov exponent along the entire unstable circular-orbit branch and its relation to the entropy bound are investigated in the Schwarzschild limit.

\section{Lyapunov exponents}

This section derives the radial Lyapunov exponents of neutral and charged massive particles and photons on unstable circular orbits. Consider a four-dimensional, static, spherically symmetric black hole with the following line element and electrostatic potential,
\begin{equation}
d{s}^{2}=-f\left( r\right) \,d{t}^{2}+\frac{d{r}^{2}}{f\left( r\right) }+{r}^{2}d{\Omega }^{2},\quad \quad {A}_{t}=\frac{Q}{r},
\label{eq:1}
\end{equation}

\noindent where $f(r)$ is the metric function. By spherical symmetry, the motion can be confined to the equatorial plane, $\theta=\pi/2$. For a test particle with charge-to-mass ratio $e$ in an electrostatic potential $A_t(r)$, the Lagrangian is~\cite{Lei2022}
\begin{equation}
\mathcal{L}=\frac{1}{2}\left( -f{\dot{t}}^{\,2}+{\dot{r}}^{\,2}/f+{r}^{2}{\dot{\phi }}^{\,2}\right) -e{A}_{t}\dot{t}.
\label{eq:2}
\end{equation}

\noindent Overdots denote derivatives with respect to proper time $\tau$. The conserved specific energy $E$ and specific angular momentum $L$ are given by
\begin{equation}
E = -\frac{\partial \mathcal{L}}{\partial \dot{t}}
  = f(r)\dot{t} + e A_t(r),
\qquad
L = \frac{\partial \mathcal{L}}{\partial \dot{\phi}}
  = r^2\dot{\phi}.
\label{eq:3}
\end{equation}

The four-velocity $u^\mu = dx^\mu/d\tau$ of a massive particle satisfies
$g_{\mu\nu}u^\mu u^\nu = -1$. In the equatorial plane, this condition reads
\begin{equation}
-f(r)\dot{t}^{\,2} + \frac{\dot{r}^{\,2}}{f(r)}
+ r^2\dot{\phi}^{\,2} = -1.
\label{eq:four-velocity}
\end{equation}

\noindent Equations \eqref{eq:3} and \eqref{eq:four-velocity} give the radial equation of motion in terms of the effective potential $V$,
\begin{equation}
{\dot{r}}^{\,2}+V=0,\quad \quad V=f\left( r\right) \left( 1+{L}^{2}/{r}^{2}\right) -{\left( E-eQ/r\right) }^{2}.
\label{eq:4}
\end{equation}

\subsection{Charged massive particles}

For given $e$ and $L$, the radius $r_0$ and specific energy $E_0$ of a circular orbit are determined by $V=V'=0$. Future-directed motion in the static exterior requires $E_0-eA_t(r_0)>0$. The condition $V(r_0)=0$ then gives
\begin{equation}
{E}_{0}=\frac{eQ}{{r}_{0}}+\sqrt{{f}_{0}\left( 1+{L}^{2}/{r}_{0}^{2}\right) }.
\label{eq:5}
\end{equation}

\noindent The circular-orbit condition $V'(r_0)=0$ becomes
\begin{equation}
f'_{0}\left( 1+{L}^{2}/{r}_{0}^{2}\right) -\frac{2{f}_{0}{L}^{2}}{{r}_{0}^{3}}=\frac{2eQ}{{r}_{0}^{2}}\sqrt{{f}_{0}\left( 1+{L}^{2}/{r}_{0}^{2}\right) }.
\label{eq:6}
\end{equation}

\noindent Here, $f_0=f(r_0)$, and primes denote derivatives with respect to $r$, with $E$, $L$, and $e$ held fixed when differentiating the effective potential. For each admissible root $r_0$ of Eq. \eqref{eq:6}, Eq. \eqref{eq:5} determines the corresponding specific energy $E_0$. An unstable circular orbit requires $V''(r_0)<0$. The second derivative of the effective potential in Eq.~\eqref{eq:4} is 
\begin{equation}
\begin{aligned}
V''&=f''\left( 1+\frac{{L}^{2}}{{r}^{2}}\right) -\frac{4f'{L}^{2}}{{r}^{3}}+\frac{6f{L}^{2}}{{r}^{4}}\\
&\quad +\frac{4eQ}{{r}^{3}}\left( E-\frac{eQ}{r}\right) -\frac{2{e}^{2}{Q}^{2}}{{r}^{4}}.
\end{aligned}
\label{eq:7}
\end{equation}

Introducing a small radial displacement, $r(\tau)=r_0+\delta r(\tau)$, the linearized equation of motion is ${d}^{2}\delta r/d{\tau }^{2}=-V''_{0}\delta r/2$. Since $\dot t_0$ is constant along the circular orbit, the growing mode has the form $\delta r(t)\propto e^{\lambda_e t}$, where the radial Lyapunov exponent with respect to coordinate time \(t\) satisfies

\begin{equation}
{\lambda }_{e}^{2}=-\frac{V''_{0}}{2{\dot{t}}_{0}^{\,2}}=-\frac{{f}_{0}^{2}V''_{0}}{2{\left( {E}_{0}-eQ/{r}_{0}\right) }^{2}}.
\label{eq:8}
\end{equation}

\noindent The subscript in ${\lambda }_{e}$ refers to the specific charge $e$, with ${\lambda }_{0}$ denoting the neutral case. The time conversion in Eq.~\eqref{eq:8} is essential when comparing a timelike orbit with a null geodesic~\cite{Cardoso2009,Guo2022,Shukla2024}. For the Coulomb potential $A_t(r)=Q/r$, Eq.~\eqref{eq:5} and Eq.~\eqref{eq:6} give the force-balance relation

\begin{equation}
\frac{eQ}{{r}_{0}^{2}\left( {E}_{0}-eQ/{r}_{0}\right) }=\frac{{f}_{0}'}{2{f}_{0}}-\frac{{L}^{2}}{{r}_{0}\left( {r}_{0}^{2}+{L}^{2}\right) }.
\label{eq:9}
\end{equation}

\noindent Substituting Eq. \eqref{eq:5} into the force-balance relation \eqref{eq:9} yields the specific charge required for a circular orbit of radius $r_0$ and angular momentum $L$,
\begin{equation}
e(r_0,L)
=
\frac{r_0(r_0^2+L^2)f_0'-2f_0L^2}
{2Q\sqrt{f_0(r_0^2+L^2)}}.
\label{eq:equilibrium_charge}
\end{equation}

\noindent Substituting Eqs.~\eqref{eq:6} and ~\eqref{eq:equilibrium_charge} into ~\eqref{eq:8} gives the radial Lyapunov exponent

\begin{equation}
{\lambda }_{e}^{2}={\left[ \frac{{\left( f'\right) }^{2}}{4}-\frac{ff''}{2}-\frac{rff'}{{r}^{2}+{L}^{2}}-\frac{{L}^{2}{f}^{2}}{{\left( {r}^{2}+{L}^{2}\right) }^{2}}\right] }_{r={r}_{0}}.
\label{eq:10}
\end{equation}

\noindent This expression agrees with the result reported in Refs.~\cite{Gao2022,Lei2022}. Although $e$ and $A_t(r)$ no longer appear explicitly in Eq. \eqref{eq:10}, the specific charge of the particle still affects the Lyapunov exponent through the orbital radius $r_0$, which is determined by Eq. \eqref{eq:6} for given $e$ and $L$.
\subsection{Neutral massive particles and photons}

For a neutral particle ($e=0$), the circular-orbit conditions
$V=V'=0$ yield~\cite{Cardoso2009,Jia2018}

\begin{equation}
{E}_{0}^{2}=\frac{2{f}_{0}^{2}}{2{f}_{0}-{r}_{0}f'_{0}},\quad \quad {L}^{2}=\frac{{r}_{0}^{3}f'_{0}}{2{f}_{0}-{r}_{0}f'_{0}}.
\label{eq:11}
\end{equation}

\noindent At fixed $L$, the second relation in Eq.~\eqref{eq:11} determines the circular-orbit radii $r_0$. An unstable circular orbit requires $V''(r_0)<0$. Setting $e=0$ in Eq.~\eqref{eq:7} and substituting the resulting
$V''(r_0)$ into Eq.~\eqref{eq:8} yields the coordinate-time Lyapunov exponent for a neutral particle,
\begin{equation}
{\lambda }_{0}^{2}=\frac{1}{2}{\left[ 2{\left( f'\right) }^{2}-ff''-\frac{3ff'}{r}\right] }_{r={r}_{0}}.
\label{eq:12}
\end{equation}

\noindent Let $\sigma$ be an affine parameter along the photon trajectory and $E_\gamma$ and $L_\gamma$ the corresponding conserved energy and angular momentum. The radial potential is $V_\gamma(r)=L_\gamma^2 f(r)/r^2-E_\gamma^2$. The circular-orbit conditions $V_\gamma(r_{\rm ph})=V_\gamma'(r_{\rm ph})=0$ yield~\cite{Cardoso2009,Claudel2001}
\begin{equation}
{E}_{\gamma }^{2}={L}_{\gamma }^{2}{f}_{\mathrm{ph}}/{r}_{\mathrm{ph}}^{2},\quad \quad {r}_{\mathrm{ph}}f'_{\mathrm{ph}}=2{f}_{\mathrm{ph}}.
\label{eq:13}
\end{equation}

\noindent At the unstable photon sphere, $V_\gamma$ has a local maximum with $V_\gamma''(r_{\rm ph})<0$~\cite{Koga2019}. The corresponding Lyapunov exponent is given by~\cite{Cardoso2009,Stefanov2010,Breton2016}

\begin{equation}
{\lambda }_{\mathrm{ph}}^{2}=-\frac{{V}_{\gamma }''\left( {r}_{\mathrm{ph}}\right) }{2{\left( dt/d\sigma \right) }_{\mathrm{ph}}^{2}}=\frac{{f}_{\mathrm{ph}}}{2}\left( \frac{2{f}_{\mathrm{ph}}}{{r}_{\mathrm{ph}}^{2}}-f''_{\mathrm{ph}}\right) .
\label{eq:14}
\end{equation}

\section{PHOTON-SPHERE BOUND IN REISSNER–NORDSTRÖM SPACETIME}

This section examines the relation between the Lyapunov exponent of the unstable photon sphere and the radial Lyapunov exponents of neutral and charged massive particles on unstable circular orbits outside
that sphere. The metric function of an RN black hole is given by~\cite{Reissner1916,Nordstrom1918}
\begin{equation}
\begin{aligned}
f&=1-\frac{2M}{r}+\frac{{Q}^{2}}{{r}^{2}},
\end{aligned}
\label{eq:RN}
\end{equation}
where $M$ and $Q$ denote the mass and electric charge of the black hole, respectively. For $M>0$ and $|Q|\leq M$, the radii of the event horizon and the unstable photon sphere are given, respectively, by~\cite{Pugliese2011Neutral,Tsukamoto2017}
\begin{equation}
\begin{aligned}
{r}_{+}&=M+\sqrt{{M}^{2}-{Q}^{2}},\\
{r}_{\mathrm{ph}}&=\frac{3M+\sqrt{9{M}^{2}-8{Q}^{2}}}{2}.
\end{aligned}
\label{eq:15}
\end{equation}

The radius of the unstable photon sphere satisfies $2M\leq r_{\rm ph}\leq 3M$~\cite{Tsukamoto2017,Hod2013}, with $r_{\rm ph}=2M$ in the extremal limit~\cite{Khoo2016} and $r_{\rm ph}=3M$ in the Schwarzschild limit. As $r_0\to r_{\rm ph}^{+}$, the orbital speed of a neutral particle on a circular geodesic approaches the speed of light as measured by a local static observer. The unstable photon sphere thus marks the inner limit of neutral timelike circular orbits~\cite{Pugliese2011Neutral}. For charged particles, the electromagnetic force can, in certain cases, support unstable timelike circular orbits between the event horizon and the photon sphere~\cite{Pugliese2011Charged}. To compare neutral and charged particles in the same radial domain, the analysis is restricted to unstable circular orbits with $r_0>r_{\rm ph}$.

\subsection{The large-angular-momentum limit}

Eq.~\eqref{eq:11} implies that $2f_0-r_0f_0'>0$ for a neutral particle on a timelike circular orbit, while the photon-sphere condition in Eq.~\eqref{eq:13} gives $2f_{\rm ph}-r_{\rm ph}f'_{\rm ph}=0$. Thus, along the family of neutral timelike circular orbits,
\begin{equation}
  r_0 \to r_{\rm ph}^{+}
    \quad\Longrightarrow\quad
    E_0 \to +\infty, \qquad |L| \to +\infty .
\label{r0}
\end{equation}

\noindent Taking this limit in Eq.~\eqref{eq:12} and using $r_{\rm ph}f'_{\rm ph}=2f_{\rm ph}$ yields
\begin{equation}
\lim _{{r}_{0}\to {r}_{\mathrm{ph}}^{+}}{\lambda }_{0}^{2}=\frac{{f}_{\mathrm{ph}}^{2}}{{r}_{\mathrm{ph}}^{2}}-\frac{{f}_{\mathrm{ph}}f''_{\mathrm{ph}}}{2}={\lambda }_{\mathrm{ph}}^{2}.
\label{eq:16}
\end{equation}
Thus, as the radius of an unstable neutral timelike circular orbit approaches $r_{\rm ph}$ from above, its radial Lyapunov exponent approaches that of the unstable photon sphere.

Throughout the RN black hole parameter range, including extremality, the circular null geodesic at $r_{\rm ph}$ is radially unstable, implying $\lambda_{\rm ph}^2>0$ ~\cite{Breton2016,Khoo2016}. By Eq.~\eqref{eq:16} and the continuity of $\lambda_0^2$ in Eq.~\eqref{eq:12}, neutral timelike circular orbits with radii sufficiently close to the photon sphere from above also satisfy $\lambda_0^2>0$ and are therefore unstable.

For a charged particle, the circular-orbit condition in Eq.~\eqref{eq:6} can be written as 
\begin{equation}
    2f_0-r_0f'_0
    = \frac{r_0^3 f'_0}{L^2}
      - \frac{2eQ\sqrt{f_0}}{|L|}
        \sqrt{1+\frac{r_0^2}{L^2}} .
    \label{eq:charged-orbit-condition}
\end{equation}

\noindent At fixed specific charge $e$, taking the joint limit
$r_0\to r_{\rm ph}$ and $|L|\to\infty$ in Eq.~\eqref{eq:10} and using the
photon-sphere condition $r_{\rm ph}f'_{\rm ph}=2f_{\rm ph}$ gives
\begin{equation}
\begin{aligned}
    \lim_{\substack{r_0\to r_{\rm ph}\\ |L|\to\infty}}
    \lambda_e^2
    &= \frac{(f'_{\rm ph})^2}{4}
       - \frac{f_{\rm ph}f''_{\rm ph}}{2} \\
    &= \frac{f_{\rm ph}^2}{r_{\rm ph}^2}
       - \frac{f_{\rm ph}f''_{\rm ph}}{2}
     = \lambda_{\rm ph}^2 .
\end{aligned}
\label{eq:charged-photon-sphere-limit}
\end{equation}

It is worth noting that when the particle and the black hole carry charges of the same sign ($eQ>0$), electrostatic repulsion can also allow the circular-orbit radius to approach $r_{\rm ph}$ at finite angular momentum~\cite{Pugliese2017}. For suitable parameter values, such particles can also have unstable timelike circular orbits between the event horizon and the photon sphere ($r_+<r_0<r_{\rm ph}$)~\cite{Pugliese2011Charged}.  The upper bound derived below holds at finite $L$ for either sign of $eQ$ and does not require this limit.

\subsection{Upper bound on the Lyapunov exponent}

The comparison can now be extended to unstable circular orbits with finite angular momentum. The first two terms in Eq.~\eqref{eq:10} depend only on the metric function and its radial derivatives, and their sum at the photon sphere equals
$\lambda_{\rm ph}^2$ by Eq.~\eqref{eq:charged-photon-sphere-limit}. This motivates the definition

\begin{equation}
F\left( r\right) =\frac{{\left( f'\right) }^{2}}{4}-\frac{ff''}{2}.
\label{eq:18}
\end{equation}

\noindent At the circular-orbit radius $r_0$, Eq.~\eqref{eq:10} gives the difference between $F(r_0)$ and the squared Lyapunov exponent,

\begin{equation}
F\left( {r}_{0}\right) -{\lambda }_{e}^{2}=\frac{{r}_{0}{f}_{0}f'_{0}}{{r}_{0}^{2}+{L}^{2}}+\frac{{L}^{2}{f}_{0}^{2}}{{\left( {r}_{0}^{2}+{L}^{2}\right) }^{2}}.
\label{eq:19}
\end{equation}

\noindent Outside the event horizon, $r_0>r_+$ and $f_0>0$. Since $r_+=M+\sqrt{M^2-Q^2}\geq M$ and $M>0$, the RN black hole condition $Q^2\leq M^2$ implies $Mr_0 > Mr_+ \geq M^2 \geq Q^2 $. Hence $Mr_0-Q^2>0$, and the radial derivative of the metric function at the orbit satisfies $f'_0 = \frac{2(Mr_0-Q^2)}{r_0^3} > 0$. The first term on the right-hand side of Eq.~\eqref{eq:19} is therefore strictly positive, and the second is nonnegative. It follows that $\lambda_e^2<F(r_0)$ for any finite angular momentum $L$ compatible with the circular-orbit conditions.

The radial dependence of $F(r)$ follows from Eqs. \eqref{eq:RN} and \eqref{eq:18}. Differentiation with respect to $r$ yields

\begin{equation}
F'\left( r\right) =-\frac{1}{2}ff'''=-\frac{6f\left( r\right) }{{r}^{5}}\left( Mr-2{Q}^{2}\right) .
\label{eq:20}
\end{equation}

\noindent Equation \eqref{eq:15} implies $r_{\rm ph}\geq 2M$. Consequently, $Mr>2M^2\geq2Q^2$ for $r>r_{\rm ph}$. Since $f(r)>0$ in this region, Eq. \eqref{eq:20} implies $F'(r)<0$. It follows that, for any circular orbit with $r_0>r_{\rm ph}$,
\begin{equation}
    F(r_0)-F(r_{\rm ph})
    = \int_{r_{\rm ph}}^{r_0} F'(r)\,dr < 0 .
\label{eq:50}
\end{equation}

\noindent At the unstable photon sphere, Eqs. \eqref{eq:13} and \eqref{eq:14} give
\begin{equation}
    F(r_{\rm ph})= \frac{f_{\rm ph}^2}{r_{\rm ph}^2}- \frac{f_{\rm ph}f''_{\rm ph}}{2} = \lambda_{\rm ph}^2 .
\label{eq:F-photon-sphere}
\end{equation}

\noindent Combining Eq.~\eqref{eq:19} with the above results and noting that $\lambda_e^2>0$ for unstable circular orbits, one obtains
\begin{equation}
    0<\lambda_e^2<F(r_0)<F(r_{\rm ph})
    =\lambda_{\rm ph}^2,\qquad r_0>r_{\rm ph}.
    \label{eq:photon-sphere-bound}
\end{equation}

In the neutral case, Eqs.~\eqref{eq:12} and \eqref{eq:18} give
\begin{equation}
\begin{aligned}
    F(r_0)-\lambda_0^2
    &= -\frac{3(f'_0)^2}{4}
       + \frac{3f_0f'_0}{2r_0} \\
    &= \frac{3f'_0}{4r_0}(2f_0-r_0f'_0).
\end{aligned}
\label{eq:neutral-exponent-difference}
\end{equation}

According to Eq.~\eqref{eq:11}, the existence of a neutral timelike circular orbit requires $2f_0-r_0f'_0>0$. Since $f'_0>0$ outside the event horizon, it follows that $\lambda_0^2(r_0)<F(r_0)$. Furthermore, using Eqs. \eqref{eq:50} and \eqref{eq:F-photon-sphere}, one obtains
\begin{equation}
    0<\lambda_0^2<F(r_0)<F(r_{\rm ph})
    =\lambda_{\rm ph}^2,\qquad r_0>r_{\rm ph}.
    \label{eq:neutral-photon-sphere-bound}
\end{equation}

Thus, throughout the RN black hole parameter range, including extremality, the radial Lyapunov exponent of a massive particle on an unstable circular orbit outside the photon sphere is bounded above by the photon-sphere exponent. The strict monotonicity of $F(r)$, however, does not imply that the radial Lyapunov exponent decreases monotonically with the orbital radius. As shown in Eq. \eqref{eq:19}, the difference between $F(r_0)$ and $\lambda_e^2$ depends on both $r_0$ and $L$, which are related by the circular-orbit condition at fixed specific charge. Establishing the monotonicity of the exponent therefore requires a separate analysis along the corresponding circular-orbit branch. The above results also impose a geometric constraint on the violation of the classical chaos bound $\lambda\leq\kappa$. It follows from Eqs.~\eqref{eq:photon-sphere-bound} and \eqref{eq:neutral-photon-sphere-bound} that, when
$\lambda_{\rm ph}\leq\kappa$, all unstable circular orbits of neutral and charged massive particles outside the unstable photon sphere satisfy $\lambda<\kappa$. Therefore, the classical chaos bound can be violated in this region only if
\begin{equation}
    \lambda_{\rm ph}>\kappa.
    \label{eq:chaos_violation_condition}
\end{equation}
Furthermore, when Eq.~\eqref{eq:chaos_violation_condition} is satisfied, Eq.~\eqref{eq:16} and the continuity of $\lambda_0$ ensure the existenc  of unstable circular orbits of neutral particles with $\lambda_0>\kappa$ just outside the unstable photon sphere.

The entropy bounds on the photon-sphere Lyapunov exponent in Eqs. \eqref{eq:photon-entropy-bound} and \eqref{eq:sharper-photon-entropy-bound}~\cite{Giataganas2024,Gallo2025}, combined with Eqs. \eqref{eq:photon-sphere-bound} and \eqref{eq:neutral-photon-sphere-bound}, yield the following inequalities for the radial Lyapunov exponents of neutral and charged massive particles on unstable circular orbits outside the unstable photon sphere of an RN black hole, respectively,
\begin{equation}
\begin{aligned}
0 < \lambda_0^2
&< \lambda_{\rm ph}^2
\leq \frac{4\pi}{27S}
< \frac{\pi}{4S}, \\[4pt]
0 < \lambda_e^2
&< \lambda_{\rm ph}^2
\leq \frac{4\pi}{27S}
< \frac{\pi}{4S},
\end{aligned}
\label{eq:entropy_bound}
\end{equation}
where $S=\pi r_+^2$ is the Bekenstein--Hawking entropy of the RN black hole~\cite{Hawking1975,Bekenstein1973}. These results extend the entropy bounds previously established for unstable circular null geodesics to massive particles on unstable circular orbits outside the photon sphere and remain valid in the extremal limit.

\section{Schwarzschild limit}

In the limit $Q=0$, the RN spacetime reduces to the Schwarzschild spacetime. Since the background electromagnetic field vanishes, the motion of the particle becomes independent of its specific
charge $e$. Substituting $f(r)=1-2M/r$ into Eqs.~\eqref{eq:11} and \eqref{eq:12} yields the specific energy, specific angular momentum, and radial Lyapunov exponent of a massive particle on a circular orbit,
\begin{equation}
\begin{aligned}
E_0^2 &= \frac{(r_0-2M)^2}{r_0(r_0-3M)}, \qquad 
L^2 = \frac{Mr_0^2}{r_0-3M}, \\[4pt]
\lambda_0^2 &= \frac{M(6M-r_0)}{r_0^4}.
\end{aligned}
\label{eq:schwarzschild-exponent}
\end{equation}
These expressions agree with the results reported in Refs.~\cite{Cornish2003,Pradhan2016}. The conditions $L^2>0$ and $\lambda_0^2>0$ restrict unstable timelike circular orbits to the interval $3M<r_0<6M$, where $3M$ and $6M$ correspond to the radii of the unstable photon sphere and the innermost stable circular orbit (ISCO), respectively~\cite{Gundlach2012,Bardeen1972}.

In Schwarzschild spacetime, the radial monotonicity of the Lyapunov exponent follows directly from Eq.~\eqref{eq:schwarzschild-exponent},
\begin{equation}
\frac{d\lambda_0^2}{dr_0}
=\frac{3M(r_0-8M)}{r_0^5}<0,
\qquad 3M<r_0<6M.
\label{eq:schwarzschild-monotonicity}
\end{equation}
Thus, the radial Lyapunov exponent decreases strictly with increasing orbital radius along the entire unstable circular-orbit branch. As $r_0\to 3M^+$, $\lambda_0^2$ approaches $1/(27M^2)=\lambda_{\rm ph}^2$, whereas it vanishes as $r_0\to 6M^-$.

Since the Bekenstein--Hawking entropy of a Schwarzschild black hole is $S=4\pi M^2$, the above results imply
\begin{equation}
0<\lambda_0^2
<\lambda_{\rm ph}^2
=\frac{1}{27M^2}
=\frac{4\pi}{27S}
<\frac{\pi}{4S}.
\label{eq:schwarzschild-entropy-bound}
\end{equation}
As pointed out in Ref.~\cite{Gallo2025}, the Lyapunov exponent of the unstable photon sphere in Schwarzschild spacetime saturates the corresponding entropy bound. The radial Lyapunov exponent of a massive particle with finite angular momentum remains below this bound. According to Eq.~\eqref{eq:schwarzschild-exponent}, the bound is approached only in the limit $r_0\to 3M^+$ and $|L|\to\infty$.

\section{Conclusions and discussion}
\label{sec:conclusions}

This study investigates the relation between the radial Lyapunov exponents of massive particles on unstable circular orbits and the Lyapunov exponent of the unstable photon sphere in RN spacetime. An analytical treatment of the circular-orbit conditions and radial perturbations establishes that, throughout the RN parameter range, including extremality, neutral and charged massive particles on unstable circular orbits outside the photon sphere satisfy
\begin{equation}
0<\lambda^2<\lambda_{\rm ph}^2,
\qquad r_0>r_{\rm ph}.
\label{eq:conclusion-bound}
\end{equation}
As the radius of an unstable circular orbit of a neutral particle approaches the photon-sphere radius from above, its radial Lyapunov exponent approaches that of the photon sphere. The Lyapunov exponent of the unstable photon sphere thus provides a natural upper bound on the radial Lyapunov exponents of massive particles on unstable circular orbits outside that sphere.

The inequality $\lambda\leq\kappa$, widely studied in classical test-particle dynamics, relates the radial instability of particle orbits to the surface gravity of the event horizon. However, as a black hole approaches extremality, the surface gravity tends to zero, whereas the radial Lyapunov exponents of unstable circular orbits outside the event horizon can remain finite and positive. This indicates that the surface gravity cannot universally constrain the radial instability of classical particle orbits. The present results demonstrate that even when $\lambda_e>\kappa$, the Lyapunov exponent of the unstable photon sphere in RN spacetime continues to provide an upper bound on the radial instability of massive particles on circular orbits outside the photon sphere. Furthermore, the previously established relation between the photon-sphere exponent and black hole entropy allows the corresponding entropy bounds to be extended to massive particles on these orbits. In particular, the sharper entropy bound is saturated by the unstable photon sphere in the Schwarzschild limit. In this case, the radial Lyapunov exponent of a massive particle decreases strictly with increasing orbital radius along the entire unstable circular-orbit branch and asymptotically approaches the corresponding entropy bound in the ultrarelativistic limit.

It should be emphasized that the present proof is restricted to circular orbits outside the unstable photon sphere. For charged particles, electromagnetic interactions can support unstable circular orbits between the event horizon and the photon sphere. The photon-sphere bound established here does not directly extend to this region. Extending the analysis to rotating black holes and spacetimes with additional matter fields may help establish whether a more general geometric upper bound exists for the radial instability of classical particle orbits.

\newcommand{\reftitle}[1]{#1,}

\end{document}